\documentclass[10pt,twocolumn,notitlepage,superscriptaddress,nofootinbib,aps,prl,longbibliography,floatfix]{revtex4-2}

\usepackage[T1]{fontenc}
\usepackage[utf8]{inputenc}
\usepackage{amsmath}
\usepackage{amssymb}
\usepackage{times}
\usepackage{graphicx}
\usepackage[hidelinks]{hyperref}
\hypersetup{pdftitle={Transient Loop Currents Drive Ultrafast Angular Momentum Transfer in Solids}}

\newcommand{\iopaff}{Beijing National Laboratory for Condensed Matter Physics and Institute of Physics, Chinese Academy of Sciences, Beijing 100190, China.}
\newcommand{\ucasaff}{School of Physical Sciences, University of Chinese Academy of Sciences, Beijing 100190, China.}
\newcommand{\songshanaff}{Songshan Lake Materials Laboratory, Dongguan, Guangdong 523808, China.}

\begin{document}
\title{Transient Loop Currents Drive Ultrafast Angular Momentum Transfer in Solids}
\author{Shengjie~Zhang}
\thanks{These authors contributed equally to this work.}
\affiliation{\iopaff}
\author{Xuande~Bu}
\thanks{These authors contributed equally to this work.}
\affiliation{\iopaff}
\affiliation{\ucasaff}
\author{Daqiang~Chen}
\affiliation{\iopaff}
\author{Chao~Lian}
\email[Corresponding author: ]{chaolian@iphy.ac.cn}
\affiliation{\iopaff}
\affiliation{\songshanaff}
\author{Sheng~Meng}
\email[Corresponding author: ]{smeng@iphy.ac.cn}
\affiliation{\iopaff}
\affiliation{\ucasaff}
\affiliation{\songshanaff}

\begin{abstract}
Ultrashort light pulses can control material properties by redistributing angular momentum among orbital, spin and lattice degrees of freedom, but the microscopic pathways governing ultrafast angular momentum transfer from electronic spins to the lattice remain unclear. Here we identify transient loop currents as an active bridge previously overlooked because of orbital quenching at equilibrium. Real-time nonadiabatic simulations of ferromagnetic nickel show that spin--orbit coupling transfers angular momentum between the spin and orbital sectors under laser excitation, producing spin flips and transient loop currents. Through electron--phonon coupling, these currents generate rotating ionic forces that launch axial phonons with finite angular momentum. As ionic motion feeds back on the electrons, changes in spin and orbital angular momentum no longer cancel, signaling a net transfer to the lattice. Transient loop currents thus store angular momentum released by the spins and drive axial phonons, suggesting a route to ultrafast optical control of magnetism and chiral lattice motion in solids.
\end{abstract}
\maketitle

\textit{Introduction}---Controlling the storage and exchange of angular momentum is central to tuning the magnetic, optical and transport properties of materials~\cite{Higo2018,Disa2020,Nova2017,Li2020,Kasahara2018,Nagaosa2010}. Femtosecond laser pulses provide a powerful means of ultrafast control by driving solids far from equilibrium to induce phase transitions, manipulate spin and orbital states and excite coherent phonons~\cite{Basini2024,Jia2026,Kirilyuk2010,beaurepaire1996,Stanciu2007,Zhang2022,Han2023,Jo2024}. Experiments on ultrafast magnetization reversal~\cite{Stanciu2007,Davies2024}, polarized phonons carrying angular momentum~\cite{Tauchert2022} and phonon-induced magnetic responses~\cite{Basini2024,Luo2023,Tang2024} show that light can redistribute angular momentum in solids on femtosecond to picosecond timescales. Yet the microscopic mechanism governing this redistribution among spin, orbital and lattice degrees of freedom remains unclear.

Established descriptions capture individual parts of the angular momentum transfer process. Three-temperature models, spin-flip scattering theories and real-time electronic calculations describe key features of spin dynamics during ultrafast demagnetization~\cite{beaurepaire1996,BalaZ2023,Battiato2010,Chen2019,Dewhurst2018,Krieger2017,Koopmans2005,Koopmans2010}. Other approaches address phonon magnetic moments and the coupling between spin and phonon angular momentum~\cite{Shabala2024,Juraschek2022,Chaudhary2024,Juraschek2019,Ren2024,Ma2024,Wu2024,Mrudul2025}. These approaches leave open the central question of what enables electronic spins to transfer substantial angular momentum to the lattice on subpicosecond timescales~\cite{Nova2017,Luo2023,Tang2024,Tauchert2022} despite the generally weak direct spin--lattice coupling~\cite{Kirilyuk2010,Vaterlaus1991}.

Orbital motion is a natural candidate for mediating angular momentum transfer from spins to the lattice. Spin--orbit coupling (SOC) enables angular momentum exchange between spins and orbitals~\cite{Zheng2022}. Electron--phonon coupling (EPC) provides a corresponding channel between orbitals and the lattice~\cite{Emeis2025,Giustino2017}. Although crystal fields generally quench orbital angular momentum at equilibrium, strong optical excitation can transiently activate orbital dynamics~\cite{Neufeld2025}, potentially opening a pathway for angular momentum transfer from spins to the lattice.

Clarifying the role of orbital motion requires tracking how the photoexcited electronic state~\cite{DeLaTorre2021} evolves under the combined influence of spin--orbit coupling and ionic motion~\cite{Davies2024,Tauchert2022,Stamm2007,Dornes2019}. To this end, we use real-time time-dependent density functional theory (rt-TDDFT) coupled to Ehrenfest molecular dynamics~\cite{Zhang2023,Wu2024,Chen2019,Sharma2022,Runge1984,TULLY1998}. This approach tracks spin, orbital and lattice dynamics by propagating noncollinear electronic states and ions together, allowing the electrons to evolve away from their instantaneous ground state.

\begin{figure*}[!t]
    \centering
    \includegraphics[width=\textwidth]{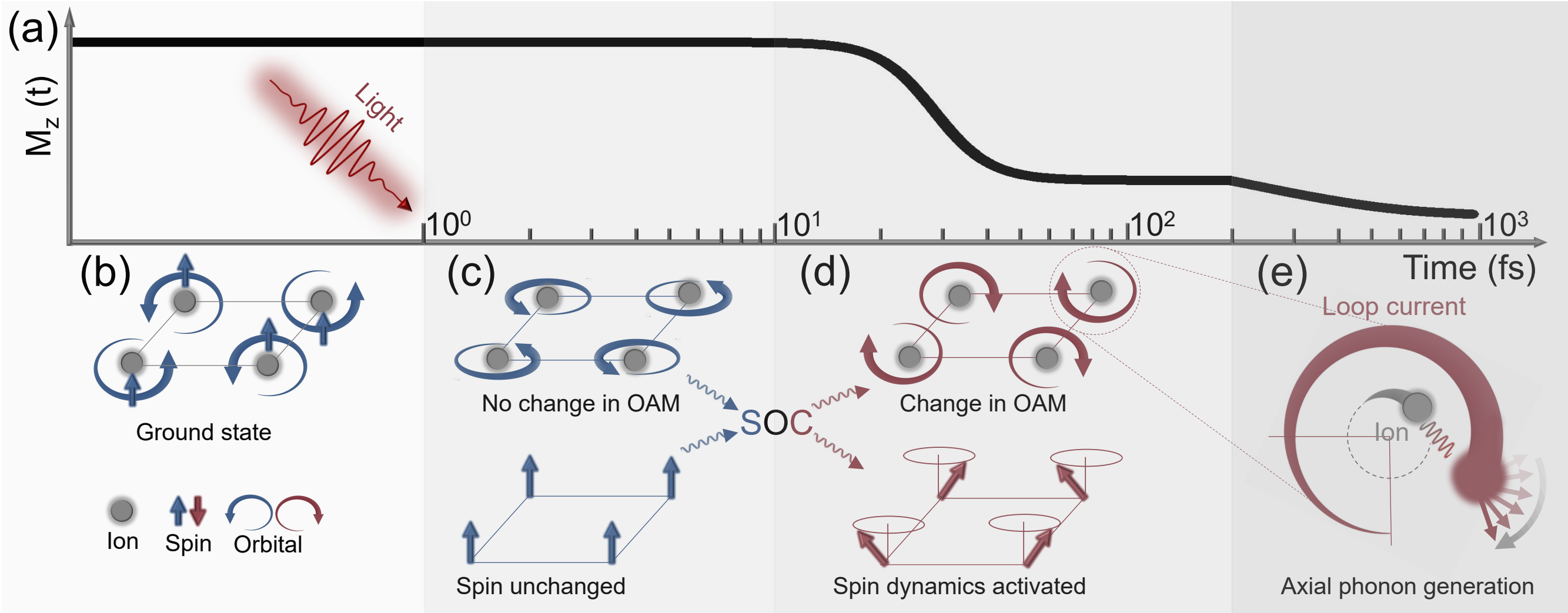}
    \caption{\textbf{Schematic of ultrafast angular momentum transfer.} (a) Time evolution of the magnetic moment after photoexcitation. (b) Ferromagnetic nickel in its ground state, with a net magnetization set by electrons with spin polarization. (c) 0--10 fs: The optical field mainly drives electronic transitions, with negligible changes in net spin and orbital angular momentum. (d) 10--200 fs: Spin--orbit coupling mediates angular momentum exchange between spin and orbital degrees of freedom, accompanied by the buildup of a transient loop current. (e) 200--700 fs: Photoexcited loop currents exert rotating forces on the ions, launching axial phonons with finite angular momentum. The ensuing lattice motion feeds back on the spin and orbital evolution, thereby closing the angular momentum transfer pathway.}
    \label{FIG1}
\end{figure*}

Here, we use ultrafast demagnetization in ferromagnetic nickel (Ni) as a model system [Figs.~\ref{FIG1}(a) and \ref{FIG1}(b)] to identify transient orbital loop currents as the microscopic engine for angular momentum transfer. A femtosecond pulse first drives the electrons out of equilibrium [Fig.~\ref{FIG1}(c)]. Spin--orbit coupling then drives nearly equal and opposite changes in spin angular momentum (SAM) and orbital angular momentum (OAM) as loop currents emerge [Fig.~\ref{FIG1}(d)]. Through electron--phonon coupling, these currents exert rotating forces on the ions, launching circularly polarized phonons (axial phonons) that carry angular momentum [Fig.~\ref{FIG1}(e)]. As the axial phonons develop, the net change in spin and orbital angular momentum agrees in magnitude with the estimated angular momentum carried by the phonons. This agreement supports angular momentum transfer from the electrons to the lattice. The loop-current mechanism may thus offer a route to optical control of coupled magnetic and chiral lattice dynamics.

\textit{Light-driven spin dynamics}---To drive ultrafast electron--spin--lattice dynamics, we model photoexcitation in the velocity gauge using a Gaussian-enveloped laser pulse. The pulse is centered at 30 fs and has a width of 8 fs, a photon energy of 0.75 eV, and a peak electric-field strength of 0.15 V/\AA{} [Fig.~\ref{FIG2}(a)]. Further details are provided in the Supplemental Material~\cite{SupplementalMaterial}. The ultrafast laser pulse drives Ni out of equilibrium, reducing the total magnetic moment around a Ni atom by approximately 25\% within 60 fs [Fig.~\ref{FIG2}(a)], in line with the ultrafast demagnetization observed in Ni~\cite{Tauchert2022}. This moment includes both spin and orbital contributions (see Supplemental Material, Sec. S5~\cite{SupplementalMaterial}).

The photoexcited Hamiltonian (see Supplemental Material, Sec.~S1~\cite{SupplementalMaterial}) shows that the external vector potential $\mathbf A(t)$ couples to electronic orbital motion, while SOC mediates angular momentum exchange between the orbital and spin degrees of freedom.

\begin{figure*}[!t]
    \centering
    \includegraphics[width=\textwidth]{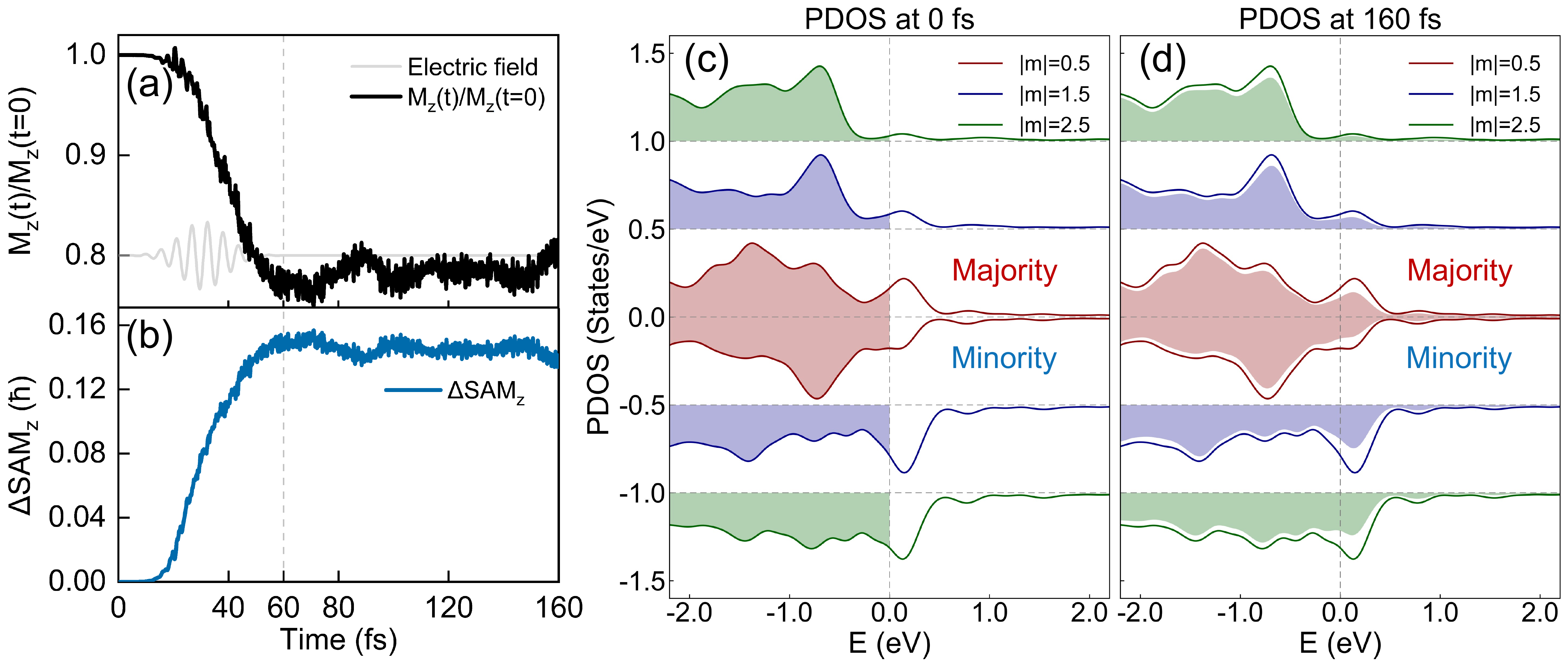}
    \caption{\textbf{Ultrafast demagnetization and photoexcited spin dynamics.} (a) Time evolution of the normalized $z$ component of the magnetic moment,
$M_z(t)/M_z(t=0)$ (black), together with the temporal profile of the applied electric field (gray). (b) Corresponding change in the $z$ component of the spin angular momentum, $\Delta\mathrm{SAM_z} = \mathrm{SAM}_z(t)-\mathrm{SAM}_z(t=0)$. The vertical dashed lines in (a) and (b) mark the end of the laser excitation. (c,d) Temporal evolution of the d-orbital projected density of states (PDOS) in the vicinity of the Fermi level (see Supplemental Material, Sec. S5~\cite{SupplementalMaterial}). Solid lines denote the PDOS, whereas the shaded areas indicate the corresponding occupations (fully shaded: occupied; unshaded: unoccupied). The upper and lower halves of each panel show the majority- and minority-spin channels, respectively. Here, $m$ denotes the projection quantum number of the total electronic angular momentum along the $z$ axis.}
    \label{FIG2}
\end{figure*}

We quantify the resulting spin dynamics using a spin density continuity equation supplemented by a source term~\cite{Jin2006},
\begin{equation}
\label{eq:spin_continuity}
\partial_t \rho^{\,\mathbf{s}}_{n\mathbf{k}}(\mathbf{r},t)
= -\,\boldsymbol{\nabla}\!\cdot \mathbf{J}^{\,\mathbf{s}}_{n\mathbf{k}}(\mathbf{r},t)
+ \mathbf{\tau}_{n\mathbf{k}}(\mathbf{r},t),
\end{equation}
where $\rho^{\,\mathbf{s}}_{n\mathbf{k}}$ and $\mathbf{J}^{\,\mathbf{s}}_{n\mathbf{k}}$ denote the spin density and the spin-current density tensor associated with the time-dependent Kohn--Sham state $\Psi_{n\mathbf{k}}(\mathbf{r},t)$ (see Supplemental Material, Sec. S1~\cite{SupplementalMaterial}). Here, $n$ and $\mathbf{k}$ denote the band and crystal momentum indices, respectively. The torque density arising from SOC is given by $\tau_{n\mathbf{k}}(\mathbf{r},t)=\mathrm{Re}\left[\Psi^\dagger_{n\mathbf{k}}(\mathbf{r},t)\hat{\tau}\Psi_{n\mathbf{k}}(\mathbf{r},t)\right]$,
with the explicit forms of $\rho^{\,\mathbf{s}}_{n\mathbf{k}}$, $\mathbf{J}^{\,\mathbf{s}}_{n\mathbf{k}}$ and $\hat{\tau}$ provided in Supplemental Material, Sec. S3~\cite{SupplementalMaterial}.

Equation~(\ref{eq:spin_continuity}) cleanly separates spin transport from nonconservation of spin angular momentum. The spin current divergence redistributes spin density, whereas the SOC torque $\tau_{n\mathbf{k}}$ drives net spin flips. Figure~\ref{FIG2}(b) shows the evolution of the spin angular momentum along the $z$ direction around a Ni atom (see Supplemental Material, Sec. S3~\cite{SupplementalMaterial}) after photoexcitation. In contrast to the magnetic moment, the spin angular momentum increases rapidly by up to 0.15 $\hbar$. Because electrons carry a negative charge, their spin magnetic moments are antiparallel to their spin angular momenta. Consequently, an increase in spin angular momentum corresponds to a decrease in the spin magnetic moment, consistent with the trend observed for the total magnetic moment.

Figures~\ref{FIG2}(c) and \ref{FIG2}(d) provide a picture of the electronic excitations underlying these dynamics. Photoexcitation promotes electrons above the Fermi level and, through SOC, induces transitions between majority and minority spin states, thereby releasing angular momentum from the spin reservoir.

\begin{figure}[!htbp]
    \centering
    \includegraphics[width=\columnwidth]{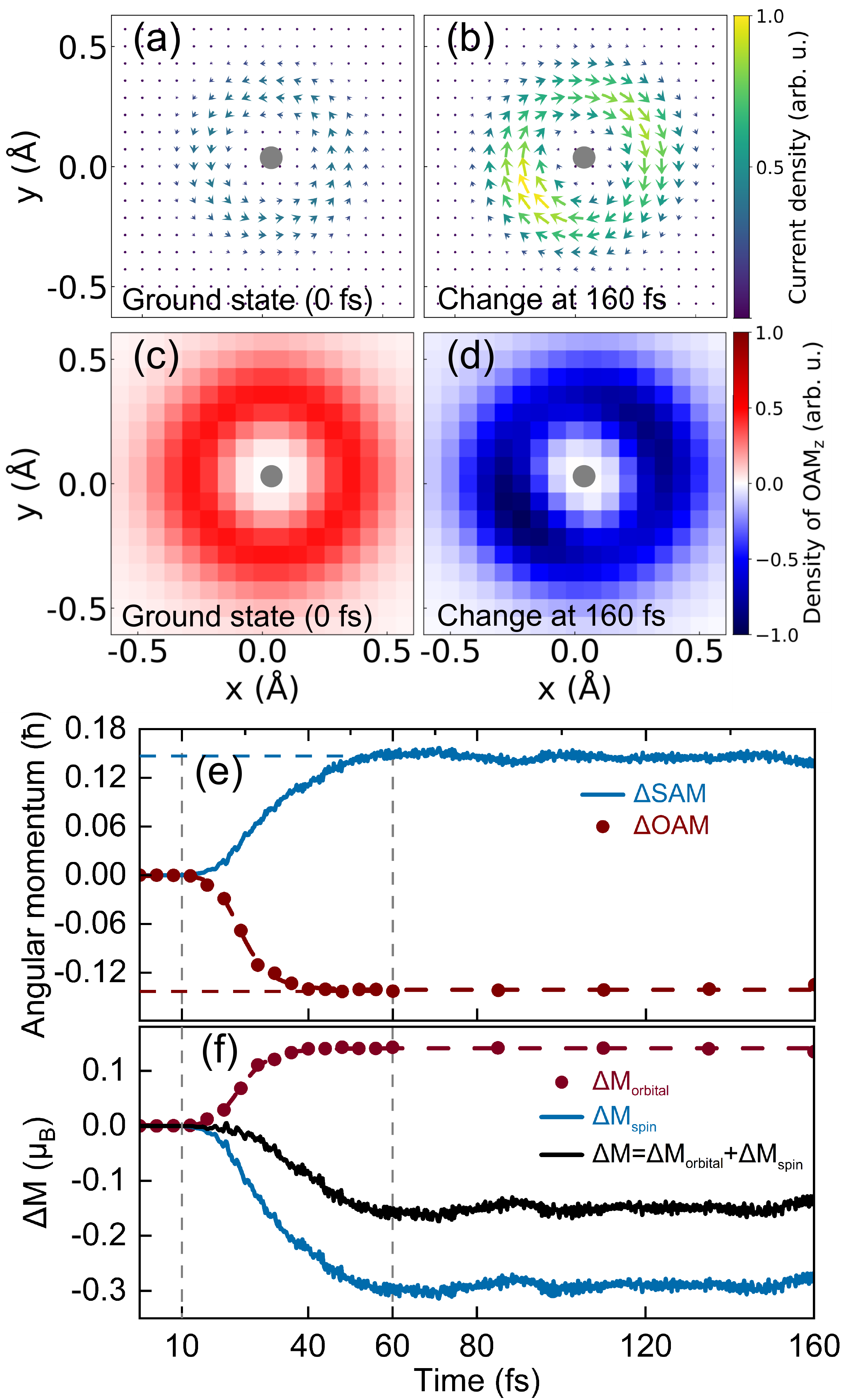}
    \caption{\textbf{Transient loop currents mediate angular momentum exchange between spin and orbital degrees of freedom.}
(a,b) Ground state current density in the $xy$ plane and its photoinduced change at $t=160\,\mathrm{fs}$. Arrow direction and color encode the direction and magnitude of the current. The gray circle marks the Ni site.
(c,d) The $z$ component of the orbital angular momentum density in the ground state (see Supplemental Material, Sec. S3~\cite{SupplementalMaterial}) and its change upon photoexcitation at $t=160\,\mathrm{fs}$. Color denotes sign and magnitude.
(e) Changes in orbital angular momentum (red) and spin angular momentum (blue); the dashed curve is a fit to $\Delta\mathrm{OAM}$.
(f) Corresponding changes in the orbital, spin and total magnetic moments (see Supplemental Material, Sec. S5~\cite{SupplementalMaterial}). The black line denotes the change in the total magnetic moment, consistent with Fig.~\ref{FIG2}(a).}
    \label{FIG3}
\end{figure}

\textit{Generation of transient loop currents}---The same SOC that mediates these spin transitions also shapes the orbital motion of the photoexcited electrons. To give a more intuitive picture of how orbital motion evolves, we absorb the SOC term into
the kinetic energy and rewrite the Hamiltonian in terms of an
effective vector potential~\cite{Jin2006}:
\begin{equation}
\label{Eq_H_2}
\hat H=\frac{\left[\mathbf{\hat p}+e\left({\mathbf A}+\mathbf A_{\mathrm{SOC}}\right)\right]^2}{2m_e}+V_{\mathrm{eff}},
\end{equation}
where $V_{\mathrm{eff}}=V-\frac{\hbar^2}{32m_e^3c^4}(\boldsymbol{\hat\sigma}\times\nabla V)^2$ with $V$ denoting the effective potential experienced by the electrons. Here, $m_e$ is the electron mass, $e$ is the elementary charge, and
$c$ is the speed of light. The term $\mathbf{A}_{\mathrm{SOC}} = \frac{\hbar}{4m_e e c^2}\boldsymbol{\hat\sigma}\times\nabla V$,
arising from SOC, acts as a spin-dependent gauge field,
generating an internal effective magnetic field
$\mathbf{B}_{\mathrm{eff}}=\nabla\times\mathbf{A}_{\mathrm{SOC}}$
even in the absence of an external magnetic field. For example, in a ferromagnetic state with spins polarized along the $z$ direction, the component perpendicular to the $xy$ plane reduces to
$B_{\mathrm{eff}}^{z}=\frac{\hbar}{4m_eec^2}\langle\sigma_z\rangle(\partial_{xx}V+\partial_{yy}V)$. As a result, photoexcited carriers experience an effective force analogous to the Lorentz force. Its transverse component curves their trajectories into circulating paths, revealing how loop currents arise around Ni ions.

In the ferromagnetic ground state of Ni, spontaneous magnetization breaks
time-reversal symmetry, and the current density circulates around the Ni
site [Fig.~\ref{FIG3}(a)]. Figure~\ref{FIG3}(b) shows the real-space signature of the loop-current mechanism described above. At $t = 160$ fs, the photoinduced change in current density exhibits a clockwise component around the Ni site, opposite to the ground-state circulation.
The $z$ component of the OAM density is positive
around the Ni nucleus in the ground state [Fig.~\ref{FIG3}(c)]
and decreases markedly upon photoexcitation, as shown by its negative
change at $t=160\,\mathrm{fs}$ [Fig.~\ref{FIG3}(d)].

To quantify the angular momentum transfer driven by this loop current, we track the time-dependent spin and orbital angular momenta of a Ni atom (see Supplemental Material, Secs. S3.1 and S5~\cite{SupplementalMaterial}), as shown in Fig.~\ref{FIG3}(e). During the first 10 fs (see Supplemental Material, Sec. S4~\cite{SupplementalMaterial}), a photoinduced current develops while both OAM and SAM remain essentially unchanged. This suggests that the pulse excites orbital motion without transferring net angular momentum to the electronic subsystem [Fig.~\ref{FIG1}(c)]. From 10 to 160 fs, SOC mediates nearly equal and opposite changes in spin and orbital angular momentum, with $|\Delta \mathrm{OAM}|\simeq|\Delta \mathrm{SAM}|\approx 0.145~\hbar$. Because the spin Land\'{e} factor is about twice the orbital factor, the decrease in the spin magnetic moment is about twice the increase in the orbital magnetic moment. The total magnetic moment therefore falls (black curve in Fig.~\ref{FIG3}(f)), even as the changes in SAM and OAM nearly cancel. Within the first 160 fs, the ions remain essentially frozen, so dissipation into the lattice is negligible and the electronic subsystem forms an effectively closed angular momentum reservoir.
The nearly compensating changes in Fig.~\ref{FIG3}(e), together with the circulating current in Fig.~\ref{FIG3}(b), point to transient loop currents as the orbital channel for angular momentum exchange.

The amplitude of the current also helps explain why this exchange is so rapid. Near the peak of the laser field at $t = 30$ fs, the current is substantially stronger than in the ground state (see Supplemental Material, Sec.~S4,
Fig.~S1(b)~\cite{SupplementalMaterial}). This enhancement points to a stronger SOC torque capable of driving femtosecond spin dynamics despite the relatively weak equilibrium SOC in Ni.

\begin{figure*}[!t]
    \centering
    \includegraphics[width=\textwidth]{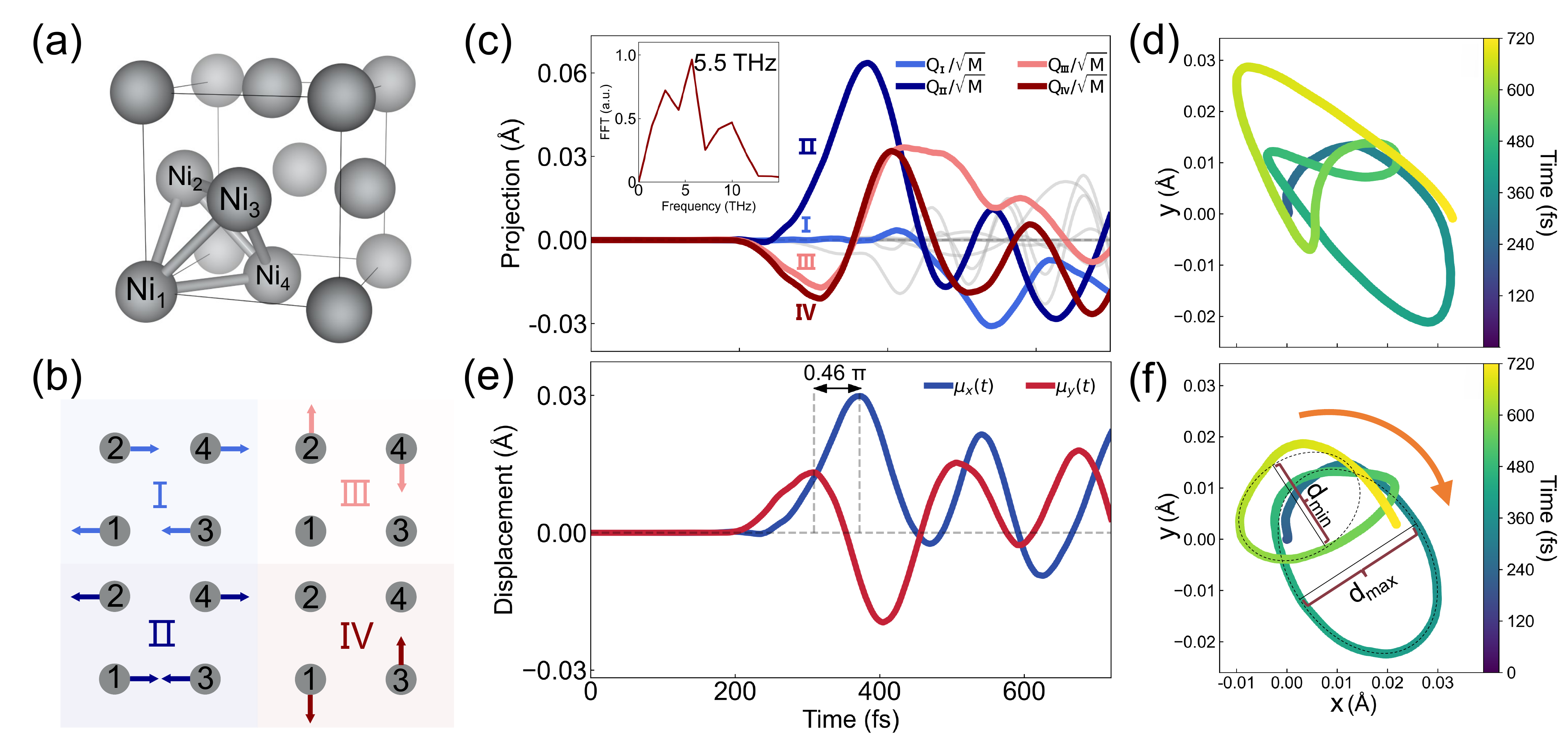}
    \caption{\textbf{Orbital loop currents launch axial phonons carrying angular momentum.}
    (a) Four atoms forming the face-centered cubic (fcc) Ni cell used in the simulations. Ni$_1$ denotes the site analyzed in Figs.~\ref{FIG2} and \ref{FIG3}.
    (b) Top views of four normal modes at 5.5~THz. Modes $Q_{\mathrm{I}}$ and $Q_{\mathrm{II}}$ are polarized along $x$, and $Q_{\mathrm{III}}$ and $Q_{\mathrm{IV}}$ along $y$.
    (c) Projection of the ionic trajectories onto the normal mode basis. Colored curves show modes I--IV and gray curves show all other modes; the inset shows the Fourier spectrum.
    (d) Ni$_1$ trajectory in the $xy$ plane.
    (e) The $x$ and $y$ components of the Ni$_1$ displacement reconstructed from the four dominant modes.
    (f) Trajectory filtered around $5.5\,\mathrm{THz}$, revealing clockwise motion. $d_{\max}$ and $d_{\min}$ denote the maximum and minimum diameters, respectively.}
    \label{FIG41}
\end{figure*}

\textit{Rotating ionic forces and axial phonons}---The spatially nonuniform current density in Fig.~\ref{FIG3}(b) reflects a redistribution of charge around the Ni sites. At site $I$, this redistribution induces a local dipole moment $\mathbf P_I(t)$, which is related to the force $\delta\mathbf F_I(t)$ on the ion through electron--phonon coupling (see Supplemental Material, Sec. S2~\cite{SupplementalMaterial}) according to
\begin{equation}
\delta\mathbf F_I(t)\propto \mathbf P_I(t).
\end{equation}

In regimes with time-reversal symmetry or negligible spin--orbit coupling, a linearly polarized pulse can induce electronic polarization that oscillates along a fixed axis. The resulting force launches linearly polarized coherent phonons~\cite{Zhang2022}. The OAM dynamics driven by demagnetization introduce a qualitative change: the emergence of an inhomogeneous loop current [Fig.~\ref{FIG3}(b)] signifies that the induced electronic dipole acquires a rotating component, implying a rotating force acting on the Ni atom. This force may help excite circularly polarized phonons.

Our results provide direct evidence that the lattice acquires angular momentum after 200~fs. The evolution of the individual phonon modes [Fig.~\ref{FIG41}(c)] shows that their oscillation amplitudes remain small during the first 200 fs, which is approximately one period of the lattice vibration, and then coherent lattice oscillations develop. The sharp peak near 5.5~THz in the displacement spectrum (inset of Fig.~\ref{FIG41}(c)) corresponds to four normal modes in which the ions move within the $xy$ plane [Fig.~\ref{FIG41}(b)]. The atom labeled $\mathrm{Ni}_1$ in Fig.~\ref{FIG41}(a) traces a clockwise path in this plane [Fig.~\ref{FIG41}(d)], consistent with an axial phonon response.

We quantify the circular polarization by analyzing the mode-resolved displacements [Fig.~\ref{FIG41}(e)] of the Ni$_1$ atom along the $x$ and $y$ directions for the four dominant phonon modes. The $y$ component leads the $x$ component by a phase shift of $\sim0.46\pi$ [Fig.~\ref{FIG41}(e)]. Accordingly, the superposition of the four modes near 5.5~THz gives Ni$_1$ a clear clockwise rotational trajectory [Fig.~\ref{FIG41}(f)]. From the trajectory diameter ($0.018$--$0.026~\text{\AA}$) extracted from Fig.~\ref{FIG41}(f), we estimate the phonon angular momentum of the Ni$_1$ atom to be $0.026$--$0.054~\hbar$ along the $-z$ direction, based on
$\left|L_z\right|=\mathcal{M}\omega \left(\frac{d}{2}\right)^2,$
where $\omega$ is the angular frequency of the phonon,
$\mathcal{M}$ is the mass of a Ni atom, and $d$ is the
diameter of the ionic trajectory. Notably, the time window for phonon excitation (200--700~fs), circular polarization, and the atomic displacement amplitude ($\sim 10^{-2}$~\AA) are all consistent with the axial phonon response reported experimentally during ultrafast demagnetization in nickel~\cite{Tauchert2022}.

\begin{figure}[!htbp]
    \centering
    \includegraphics[width=\columnwidth]{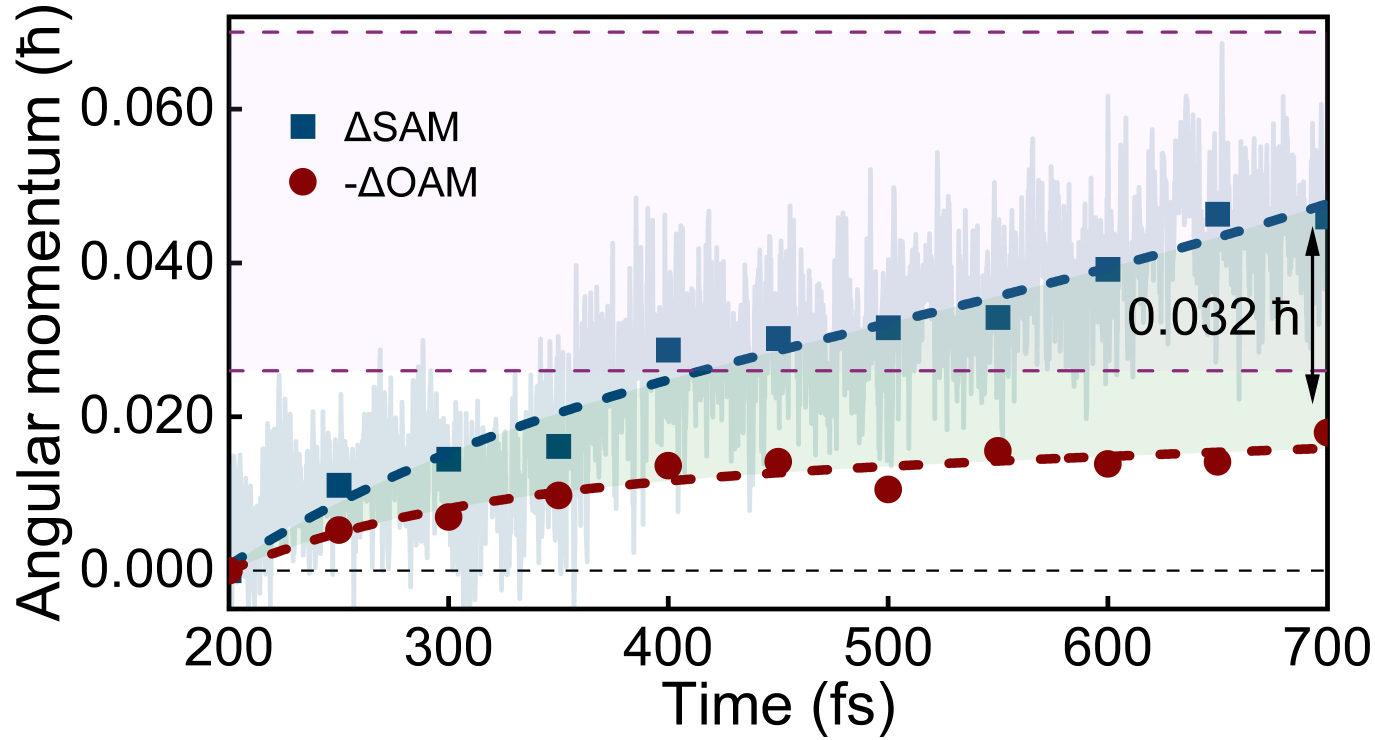}
    \caption{\textbf{Axial phonons complete the spin, orbital and lattice angular momentum transfer pathway.} Red circles show the negative of the change in orbital angular momentum, $-\Delta\mathrm{OAM}$, and the red dashed curve is a fit. The light blue curve shows the instantaneous change in spin angular momentum, $\Delta\mathrm{SAM}$; blue squares guide the eye, and the blue dashed curve is a fit. The green shaded region highlights the difference between $\Delta\mathrm{SAM}$ and $-\Delta\mathrm{OAM}$. The purple shaded region between the two purple lines spans from $|L_z|^{\min}$ to $|\Delta\mathrm{OAM}|_{700\,\mathrm{fs}}+|L_z|^{\max}$, where $|L_z|^{\min}$ and $|L_z|^{\max}$ denote the minimum and maximum phonon angular momenta, respectively. All angular momentum changes in this figure are measured relative to $t=200$ fs.}
    \label{FIG5}
\end{figure}

\textit{Electron-to-lattice angular momentum transfer}---The emergence of axial phonons raises a natural question: where does the phonon angular momentum come from? Before the ions begin to move appreciably, angular momentum exchange is
effectively confined to the spin and orbital degrees of freedom. However,
once the lattice begins to respond ($t \gtrsim 200$~fs), the gain in spin
angular momentum is approximately three times the loss in orbital
angular momentum near the Ni$_1$ atom (Fig.~\ref{FIG5}). This imbalance reflects the different
strengths of EPC and SOC and results in a net increase in electronic angular
momentum. Between 200 and 700 fs, the electronic angular momentum around Ni$_1$ increases by approximately $0.032~\hbar$ ($\Delta\mathrm{SAM}+\Delta\mathrm{OAM}$). The magnitude of this increase falls within the range estimated for the vibrational angular momentum of the Ni$_1$ atom ($0.026$--$0.054~\hbar$), providing evidence for angular momentum exchange between the electrons and the lattice. These dynamics point to an indirect pathway from spin to lattice mediated by transient orbital loop currents. This orbital contribution should therefore be considered when interpreting experimental signatures of axial phonons in Ni~\cite{Tauchert2022}, even though orbital angular momentum is generally quenched at equilibrium.

\textit{Summary and discussion}---The transfer of angular momentum in Ni can be described by the effective potential
\begin{equation}
\begin{aligned}
    U_{\mathrm{eff}}&= \alpha_{\mathrm{SOC}}\,\hat{\boldsymbol{\sigma}}_i
       \cdot \hat{\mathbf{L}}_i^{\mathrm{OAM}} + \lambda_{\mathrm{EPC}}\,\boldsymbol{\mu}_I(t)
       \cdot \mathbf{P}_I(t),
\end{aligned}
\label{Eq_sop}
\end{equation}
where $i$ and $I$ label electrons and ions, respectively, and repeated indices are summed over. $\boldsymbol{\mu}_I$ denotes the displacement of ion $I$. The coefficients $\alpha_{\mathrm{SOC}}$ and $\lambda_{\mathrm{EPC}}$ characterize the effective SOC and EPC strengths, respectively. The SOC term enables angular momentum exchange between spins and photoinduced loop currents, which act as a transient reservoir despite the strong quenching of orbital angular momentum at equilibrium.
Through the EPC in the second term, these currents generate rotating ionic forces that impart angular momentum to phonons, whose motion further modifies the net electronic angular momentum. Transient loop currents thus provide the previously overlooked orbital link and angular momentum reservoir between the distinct spin and lattice degrees of freedom, establishing a microscopic pathway for ultrafast angular momentum transfer.

Because SOC and EPC are widespread, this mechanism may extend to other solids that support photoinduced, spatially inhomogeneous loop currents. For example, we predict that even linearly polarized light could excite circularly polarized phonons in nonmagnetic, topologically trivial materials by inducing such currents~\cite{Neufeld2025}. Our findings open the prospect of harnessing orbital degrees of freedom to control magnetism, orbital order, and circularly polarized phonons, complementing approaches that directly excite spins or the lattice~\cite{Stanciu2007,Nova2017}.

\textit{Acknowledgments}---We acknowledge partial financial support from the National Key Research and Development Program of China (No. 2021YFA1400201, No.~2024YFA1408603), National Natural Science Foundation of China (No. 12450401), and Chinese Academy of Sciences (YSBR-047, YSBR-120, and YSBR-143).

\nocite{Lian2018,VanDijk2017,You2021,Tully2012,Perdew1996,Tully1990}
\bibliography{BibRef}

\end{document}